\pdfoutput=1 
\documentclass[aps,footinbib,twocolumn,prl,showpacs,amsmath,amssymb,10pt]{revtex4-1}
\usepackage{graphicx}
\usepackage{scrextend}
\usepackage{shuffle}
\usepackage{manfnt,pifont}
\usepackage{amsmath,amssymb,graphicx,booktabs,tikz}

\usepackage{url}

\begin{document}

%\preprint{}

\title{The Ten-Dimensional $AdS$ Virasoro-Shapiro Amplitude }

\author{Luis F. Alday$^a$}
\author{Nadav Drukker$^b$}

\affiliation{$^a$ Mathematical Institute, University of Oxford, Oxford, OX2 6GG, United Kingdom\\
$^b$Department of Mathematics, King’s College London, London, WC2R 2LS, United Kingdom}

\begin{abstract}
We study how ten-dimensional Lorentz symmetry emerges
in the flat-space limit of string theory on
$\mathrm{AdS}_5\times S^5$ and how it is broken by
curvature. Combining worldsheet factorisation, 
precision results from integrability, and standard assumptions, we obtain the
first five curvature corrections to the AdS
Virasoro-Shapiro amplitude for arbitrary Kaluza-Klein
modes. By choosing a transform that treats the AdS
and sphere directions symmetrically, we use these results to explore
general ten-dimensional kinematics in the large-charge
limit. We recover the flat-space Virasoro-Shapiro
amplitude and obtain explicit worldsheet representations
for its first two curvature corrections. Remarkably,
the breaking of ten-dimensional Lorentz symmetry at
first order is entirely encoded in a single insertion
of the background Ricci tensor, multiplying a universal
scalar worldsheet integral.
\end{abstract}

\maketitle

\noindent{\bf Virasoro-Shapiro on $AdS$.} 
~One of the remarkable features of string theory is that the
exchange of infinitely many particles can be described by a
single integral. A particularly striking example is the
Virasoro-Shapiro amplitude, which describes the tree-level
scattering of four gravitons in flat space. Once three punctures
on the sphere have been fixed, one simply integrates over the
position of the fourth. This simple worldsheet integral encodes
a wealth of information about the theory, from the spectrum of
massive string states and the higher-derivative corrections to
Einstein gravity to the characteristic softness of string
scattering at high energies.

How much of this simplicity survives in curved backgrounds in
the presence of Ramond-Ramond fluxes? A particularly interesting
setting in which to address this question is type IIB string
theory on $\mathrm{AdS}_5\times S^5$. Through the AdS/CFT
correspondence, the AdS Virasoro-Shapiro amplitude is related
to the four-point function of the stress-tensor multiplet in
planar $\mathcal{N}=4$ super Yang--Mills theory. As such, it
encodes detailed information about the spectrum and OPE
coefficients of the dual gauge theory. In this Letter we study
this amplitude in an expansion around flat space, with expansion parameter
$\epsilon=\alpha'/R^2=1/\sqrt{\lambda}$
\begin{equation}
 A(S,T)=A^{(0)}(S,T)+ \epsilon A^{(1)}(S,T)
 +\epsilon^2 A^{(2)}(S,T)+\cdots
\end{equation}
In flat space a textbook computation gives the Virasoro Shapiro amplitude as a worldsheet integral. Curvature corrections are given by the same integral expression decorated by the extra insertion of single-valued multiple polylogarithms\cite{Alday:2023jdk,Alday:2023mvu}
\begin{equation}
A^{(k)}(S,T) = \frac{1}{U^2}\int \frac{d^2z}{\pi} \frac{|z|^{-2S}|1-z|^{-2T}}{|z|^2|1-z|^2} 
G^{(k)}(S,T;z).
\label{ws}
\end{equation}
Here $U=-S-T$. This representation was first found by exploiting the correspondence between curvature corrections around flat-space and the spectrum and structure constants of short operators in planar ${\cal N}=4$ SYM around strong coupling\cite{Alday:2022uxp,Alday:2022xwz} . Very recently this structure was shown to actually follow from a worldsheet perspective \cite{Alday:2026xfe,Alday:2026pij}, see also \cite{Cho:2026agh}. This worldsheet perspective led to a further factorised structure for the integrand \cite{Alday:2026ukh}. 

In this letter we combine the factorised structure of \cite{Alday:2026ukh} with the detailed analytic results of \cite{NADAV} for the spectrum of short operators in planar ${\cal N}=4$ SYM at strong coupling. Together with a set of structure constants obtained
from integrability, this allows us to compute the first five curvature corrections to the $AdS$ VS amplitude for arbitrary $KK$-modes on the $S^5$. There is an important physical motivation for considering arbitrary KK modes. For fixed KK charges,
the components of the external momenta along $S^5$ vanish in string units as the radius becomes large.
To explore general ten-dimensional kinematics one must simultaneously take the KK charges to be
large~\cite{Aprile:2020luw}. This allows us to address a particularly
interesting question. How does ten-dimensional Lorentz symmetry emerge in the flat-space limit,
and how precisely is it broken by curvature? By choosing a
transform that treats the AdS and sphere directions
symmetrically, we find a remarkably simple answer.
In particular, the first curvature correction admits
a direct geometrical interpretation in terms of the
background Ricci tensor.

For general KK-modes, the corresponding amplitude is defined from the correlator of four half-BPS operators ${\cal O}_p(x,y)$  in ${\cal N}=4$ SYM. These operators have protected dimensions $\Delta=p$, transform in the $[0,p,0]$ representation of the $SO(6)_R$ symmetry group, and are labelled by a point $x$ in the boundary of $AdS$ and a null vector $y^2=0$. Supersymmetric Ward identities can be solved in terms of a reduced correlator, from which we define the reduced Mellin amplitude $M(s,t;y_{ij})$.
\begin{equation}
\label{MellinT}
\begin{aligned}
\mathcal T(U,V;y_{ij})
&=\int\frac{ds\,dt}{(4\pi i)^2}\,
U^{s/2+(\Sigma-2)/3}V^{-\delta_{23}}\\
&\quad\times M(s,t;y_{ij})
\prod_{i<j}\Gamma(\delta_{ij}),
\end{aligned}
\end{equation}
here $\Sigma=\frac12\sum_i p_i$, $y_{ij}=y_i \cdot y_j$, and we use shifted $AdS$ Mellin variables such that $s+t+u=0$. Furthermore
\begin{equation}
\begin{gathered}
\delta_{ij}=\frac{p_i+p_j-s_{ij}}2-(\Sigma-2)/3,\\
s_{12}=s_{34}=s,\quad s_{14}=s_{23}=t,\quad
s_{13}=s_{24}=u.
\end{gathered}
\end{equation}
We find it convenient to expand the reduced Mellin amplitude as
\begin{equation}
M(s,t;y_{ij}) = \sum_{n_{ij}} {\cal M}(s,t;n_{ij}) \prod_{i<j} \frac{y_{ij}^{n_{ij}}}{n_{ij}!}
\end{equation}
the sphere Mellin variables are non-negative $n_{ij} \geq 0$. In addition, the $AdS$ Mellin variables and the sphere Mellin variables satisfy the constraints
\begin{equation}
\sum_{j\ne i}\delta_{ij}=p_i+2,~~~\sum_{j \neq i} n_{ij}=p_i-2. 
\end{equation}
From the Mellin amplitude, we then define the $AdS$ VS amplitude~\footnote{The supergravity contribution can be
treated separately. As discussed in
\cite{Alday:2026ukh}, it can give rise to
distributional contributions at $\beta=0$.
These subtleties are avoided by working at
generic $\Sigma$ and analytically continuing
the resulting expressions.}
\begin{equation}
\begin{aligned}
\label{BorelAdS}
\mathcal M(s,t;n_{ij})
&=\frac{(\alpha'/R^2)^3}{\Gamma(\Sigma-1)}
\int_0^\infty d\beta\,e^{-\beta}\beta^{\Sigma+1}\\
&\quad\times\mathcal A\!\left(
\frac{\alpha'\beta s}{2R^2},
\frac{\alpha'\beta t}{2R^2};n_{ij}
\right).
\end{aligned}
\end{equation}
The $AdS$ VS amplitude admits an expansion around flat space, for finite $n_{ij}$
\begin{equation}
 A(S,T;n_{ij})
=\sum_{k=0}^\infty
\epsilon^k
A^{(k)}(S,T;n_{ij}).
\end{equation}
With $\mathcal A^{(0)}(S,T;n_{ij}) =\mathcal A^{(0)}(S,T)$ the usual Virasoro-Shapiro amplitude in flat space. 

\bigskip
\noindent{\bf Computing the amplitude.} 
~Our first task is to compute the amplitude in a curvature expansion. In flat space the Virasoro-Shapiro amplitude has a tower of single poles at $S=n$, corresponding to the exchange of particles of mass $m=2\sqrt{n}$ and spin $\ell$. As we take into account $AdS$ curvature corrections, exchanged particles are labelled by the same $(n,\ell)$, together with an extra index $I$ labelling the species. In addition, higher order poles are generated. For a single exchange  \cite{Alday:2022uxp}
\begingroup
\thinmuskip=1.5mu
\medmuskip=2mu plus 1mu minus 1mu
\thickmuskip=3mu plus 1mu minus 1mu
\begin{equation}
A_{n,\ell}(S,T) = \frac{R^{(0)}(T)}{S-n} + \epsilon \sum_{p=1}^4 \frac{R_p^{(1)}(T)}{(S-n)^p}+ \epsilon^2 \sum_{p=1}^7 \frac{R_p^{(2)}(T)}{(S-n)^p} +\cdots
\end{equation}
The location of the poles is determined by the string level $n$, while the residues are determined by the spin and the $AdS$ mass of the particle being exchanged. Through the $AdS/CFT$ duality, the $AdS$ mass and the structure constants map to the spectrum of anomalous dimensions and OPE coefficients of planar ${\cal N}=4$ SYM
\begin{align}
\tau_{n,\ell;I} = 2\sqrt{n} \lambda^{1/4} -\ell-2+ \frac{\tau_2(n,\ell;I)}{\lambda^{1/4}} + \frac{\tau_4(n,\ell;I)}{\lambda^{3/4}} + \cdots\\
\hat C_{n,\ell;I} = {\cal N}_{n,\ell}\left(f_0(n,\ell;I)+\frac{f_2(n,\ell;I)}{\lambda^{1/2}}+\frac{f_4(n,\ell;I)}{\lambda}+\cdots \right)
\end{align}
\endgroup
where  $\hat C_{n,\ell;I} $ are normalised such that only integer powers of $1/\sqrt{\lambda}$ appear in the expansion, see
\cite{Alday:2024ANVZ,CaronHuot:2024CCZ,Basso:2025BG}. In general, for a given $(n,\ell)$ there is an extra index $I$, denoting the species. These represent different superconformal primaries with the same dimension at leading order $\lambda^{1/4}$, labelled by the same $(n,\ell)$. The leading Regge trajectory is non-degenerate - for each fixed symmetric traceless representation of $SO(6)_R$ -
with the multiplicities increasing rapidly as we move further down the spectrum~\cite{Alday:2023flc,Julius:2024ewf}. 

The precise relation between this data and the residues at $S=n$ was worked out in \cite{Alday:2022uxp}. In principle, the full knowledge of the spectrum and OPE coefficients for every species would fix the $AdS$ Virasoro-Shapiro amplitude. This is not surprising as is equivalent to the CFT statement that the CFT data, dimensions and OPE coefficients, fix higher point correlators. In particular, enough analytic knowledge of the spectrum and OPE coefficients around strong coupling would give the $AdS$ Virasoro-Shapiro amplitude as an expansion around flat space,  and over
the past few years integrability has become a very efficient tool
for computing such data~\cite{Ekhammar:2024rfj,Ekhammar:2026sli,Julius:2024ewf,Bercini:2022SoV,Bargheer:2026SoV}.  In practice, however, the exponential growth of degeneracies as
we move to higher Regge trajectories makes this hard. In this letter we use the dimensions for operators in the leading and subleading Regge trajectories, computed analytically around strong coupling by \cite{NADAV}, together with a set of structure constants obtained
by combining the hexagon formalism~\cite{Basso:2015zoa,Basso:2022nny}
with separation of variables~\cite{Bercini:2022SoV,
Bargheer:2026SoV,Ekhammar:2026sli} and strong-coupling
techniques developed in~\cite{Basso:2025BG} \footnote{We assume that the bottom-bridge determinant
formula extends to daughter trajectories and that the
adjacent-bridge relation extends beyond Konishi along
the leading Regge trajectory.}. We supplement that information with a factorised integral representation 
\begin{align}
&\resizebox{.88\columnwidth}{!}{$\displaystyle G(S,T,n_{ij};z)=e^{\epsilon{\cal W}_3(S,T;z)+\epsilon^2{\cal W}_5(S,T;z)+\cdots}\,{\cal R}(S,T,n_{ij};z)$} \\
&{\cal R}(S,T, n_{ij};z)=1+\epsilon{\cal R}^{(1)}+\epsilon^2{\cal R}^{(2)}+\cdots
\end{align}
where the functions ${\cal W}_{2k+1}(S,T;z)$ are computed by the bosonic model of  \cite{Alday:2026ukh}. They are homogeneous polynomials of degree $k+1$ in $S,T$ and SVMPLs of homogeneous weight $2k+1$ in $z$. They give the universal part of the amplitude. All dependence on $n_{ij}$ is carried by ${\cal R}$, whose coefficients ${\cal R}^{(k)}(S,T,n_{ij};z)$ have the form
\begin{equation}
{\cal R}^{(k)}
=\frac{1}{(S+T)^k}
\sum_{|w|+|w'|\leq 2k}
P_{k,w,w'}\,\zeta_w\,{\cal L}_{w'}(z),
\end{equation}
where $P_{k,w,w'}(S,T;n_{ij})$ are homogeneous
polynomials of degree $|w|+|w'|$ in $S,T$.

 This is then supplemented with the following constraints
 \begin{enumerate}
 \item {\rightskip=0pt plus 0.15em Crossing symmetry under simultaneous exchange of $(S,T,U)$ and the corresponding crossing in $n_{ij}$.\par}
 \item Regge boundedness.
 \item The low energy expansion should be consistent with supergravity on $AdS_5 \times S^5$ \cite{Rastelli:2016nze}.
\item The low energy expansion should be consistent with localisation constraints \cite{Binder:2019jwn,Chester:2020dja}. 
\item Assumptions on the polynomial dependence on the $KK$ charges. We assume polynomial dependence on $n_{ij}$, with $\text{deg}_{n_{ij}} A^{(k)} \leq 2k$. We further impose a combined bound $m+D \leq 2k+1$ on the coefficient of $\epsilon^k$ in $\log G$, where $m$ denotes the transcendental weight and $D$ the polynomial degree in $n_{ij}$. This is observed for the first curvature corrections, and assumed for the higher ones. 
 \end{enumerate}
With this we have managed to compute the first five curvature corrections for general KK-modes~\footnote{At fifth order we also use a conjecture for
one-loop worldsheet fluctuations for arbitrary KK modes, 
 an independently developed generalisation of
the proposal in~\cite{Ekhammar:2026Order4} for $p_i=2$.}. For the special case $p_i=2$ they reproduce the results of \cite{Alday:2026ukh,Ekhammar:2026deo} for the third curvature correction, and \cite{Ekhammar:2026Order4} for the fourth curvature correction. Our results are included in the ancillary file. In the next section we discuss their remarkable properties.

\bigskip
\noindent{\bf Structure of the results.} 
~ We now present our results for $A^{(k)}(S,T;n_{ij})$. Let us start by setting some notation. First, we denote by $A^{(k)}(S,T)$ the usual $AdS$ Virasoro-Shapiro amplitude for $p_i=2$. Then we introduce the following notation for the $S^5$ Mellin variables
\begin{equation}
\begin{aligned}
n_s&=n_{12}+n_{34},&c_s&=n_{12}-n_{34},\\
n_t&=n_{14}+n_{23},&c_t&=n_{14}-n_{23},\\
n_u&=n_{13}+n_{24},&c_u&=n_{13}-n_{24}.
\end{aligned}
\end{equation}
Note that the differences $c_i$ are entirely
determined by the external charges $p_i$, while
\begin{equation}
N\equiv n_s+n_t+n_u=\Sigma-4.
\end{equation}
We will be interested in the large charge limit
$N \to\infty$, keeping fixed the ratios
\begin{equation}
\nu_i=\frac12\left(\frac{n_i}{N}-\frac13\right),
\qquad
\gamma_i=\frac{c_i}{N},
\end{equation}
where $i=s,t,u$ and $\sum_i\nu_i=0$. The first curvature correction was computed for
$\langle 22pp\rangle$ in \cite{Fardelli:2023fyq}
and subsequently for arbitrary KK charges in
\cite{Wang:2025pjo}. We find our result reproduces theirs and furthermore, it
admits a remarkably simple representation in
terms of differential operators acting on the
flat-space amplitude,
\begin{equation}
\begin{aligned}
A^{(1)}(S,T;n_{ij})={}&
N^2\mathcal D_\nu A^{(0)}(S,T)\\
&+N\big(2\mathcal D_\nu+\mathcal B\big)
A^{(0)}(S,T)\\
&+A^{(1)}(S,T),
\end{aligned}
\end{equation}
where we have introduced the differential operators
\begin{equation}
\begin{aligned}
\mathcal D_\nu&=\nu_s\partial_S+\nu_t\partial_T,\\
\mathcal B&=-\frac16\left(
S\partial_S^2+T\partial_T^2
+2U\partial_S\partial_T\right).
\end{aligned}
\end{equation}
This expression is exact in $N$ and independent
of $\gamma_i$. In particular, the entire charge
dependence at this order is generated by differential
operators acting on the flat-space amplitude. 
At second order the operator multiplying $A^{(0)}$
in (18) acts on $A^{(1)}$. Suppressing unshifted
arguments $(S,T)$, we find
\begin{equation}
\label{eq:kk-second}
\begin{aligned}
&A^{(2)}(S,T;n_{ij})= A^{(2)}
 +N[(N+2)\mathcal D_\nu+\mathcal B]A^{(1)}\\
&\enspace+N\mathcal P_{N,\nu}A^{(0)}
 +\sum_{\rm cyc}\frac{w_u}{8(S^2+ST+T^2+U)}\\
&\quad\times\Big\{(S^2+T^2-1)A^{(1)}
                   +\mathcal L_{ST}A^{(0)}\\
&\quad\;\;-(U+1)^2[A^{(1)}\!(S-1,T)
                  +A^{(1)}\!(S,T-1)]\Big\},
\end{aligned}
\end{equation}
where all dependence on the charge differences is
carried by the channel weights
\begin{equation}
\label{eq:kk-channel-weight}
 w_u=2(N+2)n_u-N(N+4)-c_u^2 .
\end{equation}
The cyclic sum permutes $(S,T,U)$ and $(s,t,u)$
together. Only $A^{(1)}$ appears at shifted arguments.
We give $\mathcal P_{N,\nu}$ and $\mathcal L_{ST}$
in the appendix. 

 Higher curvature corrections are more complicated, but they organise quite nicely around a large $N$ expansion. For example, at leading order we find the following suggestive result
\begin{equation}
A^{(k)}(S,T;n_{ij}) = \frac{N^{2k}}{k!} {\cal D}^k_{\nu} A^{(0)}(S,T)+\cdots
\end{equation}
This holds for all curvature corrections computed in this paper, and we assume it is true for all $k$. In the large $N$ limit this leads to the 10D structure predicted by \cite{Aprile:2020luw}. We now discuss this structure plus corrections around it.  

\bigskip
\noindent{\bf 10D Kinematics}  In the usual curvature expansion of the $AdS$ Virasoro-Shapiro amplitude one studies the amplitude for the lowest Kaluza-Klein mode $p_i=2$ and in the flat space limit obtains the Virasoro-Shapiro amplitude in a configuration in which momenta and polarisation vectors span different spaces, corresponding to the tangent directions along $AdS_5$ and $S^5$ respectively. By considering general $KK$ modes with large charge on the $S^5$ one can explore 10D configurations \cite{Aprile:2020luw}~\footnote{A 10D picture arises also in the supergravity regime \cite{Caron-Huot:2018kta}, but this is broken by stringy corrections.}\nocite{Caron-Huot:2018kta}. This can be done by studying our results in the large $N$ limit, order by order in the curvature expansion. A remarkable ten-dimensional structure arises if we treat the $AdS_5$ and $S^5$ parts of our background more democratically. Similar treatments have been presented in  \cite{Abl:2020dbx,Aprile:2020mus,Aprile:2022tzr}. 
Following \cite{Abl:2020dbx}, we introduce the generating
function of reduced correlators
\begin{equation}
 {\cal T}(U,V;y_{ij})=
 \sum_{p_1,p_2,p_3,p_4\geq 2}
 {\cal T}_{p_1p_2p_3p_4}(U,V;y_{ij}).
\end{equation}
We define its Mellin representation as
\begin{equation}
\begin{aligned}
 &{\cal T}(U,V;y_{ij})
 =\int[d\delta^+d\delta^-]\,
 {\cal M}(\delta^+_{ij},\delta^-_{ij})\\
 &\quad\times
 U^{\frac12(\delta^+_{13}+\delta^+_{14}
 +\delta^+_{23}+\delta^+_{24})-2}
 V^{-\delta^+_{23}}
 \prod_{i<j}
 \frac{\Gamma(\delta^+_{ij})\Gamma(\delta^-_{ij})}
 {(-y_{ij})^{\delta^-_{ij}}}.
\end{aligned}
\end{equation}
see for example \cite{Fernandes:2025eqe}. Here the Mellin variables associated with AdS$_5$
and $S^5$ satisfy
\begin{equation}
 \sum_{j\neq i}
 (\delta^+_{ij}+\delta^-_{ij})=4,
\end{equation}
The integration runs over eight independent Mellin
variables, each with measure $d\delta/(2\pi i)$.
The sphere integrals are understood by taking
residues at $\delta^-_{ij}=-n_{ij}$, with
$n_{ij}\in\mathbb Z_{\geq0}$. Note that the Mellin constraints are invariant under
the simultaneous exchange
\begin{equation}
 \delta^+_{ij}\leftrightarrow\delta^-_{ij}
\end{equation}
We would like to define a ten-dimensional amplitude from this Mellin amplitude. Let us first count the number of degrees of freedom. Consider four ten-dimensional massless momenta $P_i=(k_i,q_i)$, with $k_i \in \mathbb{R}^{1,4}$, $q_i \in \mathbb{R}^5$ satisfying
\begin{equation}
k_i^2+q_i^2=0,~~\sum k_i = \sum q_i =0.
\end{equation}
A convenient parametrisation of the relevant degrees of freedom is given by $\mu_i=q_i^2=-k_i^2$ together with 
\begin{align}
{\bf S} = -\frac{1}{4}\left((k_1+k_2)^2+(q_1+q_2)^2 \right)\\
H_s=  \frac{1}{2}\left(-(k_1+k_2)^2+(q_1+q_2)^2 \right)
\end{align}
and so on. Then 
\begin{align}
{\bf S} +{\bf T} +{\bf U} =0,~~~~H_s+H_t+H_u = \sum_{i=1}^4 \mu_i
\label{10Dconstraints}
\end{align}
Then the 10D amplitude depends on
\begin{align}
{\cal A}_{10D}({\bf S},{\bf T},H_s,H_t,H_u; \mu_i)
\end{align}

\bigskip
\noindent{\bf A democratic transform.}  
We now define how to compute ${\cal A}_{10D}$ from a given Mellin amplitude ${\cal M}(\delta^+_{ij},\delta^-_{ij})$. We restrict our attention to contact diagrams, since the supergravity contribution can be treated separately. We define the transform as follows. Consider a polynomial $P\left(H_I+2{\bf S}_I,H_I-2{\bf S}_I,\mu_i\right)$ in the space of 10D amplitudes, where $I=s,t,u$ denotes the channel so that ${\bf S}_{s}={\bf S}$, ${\bf S}_{t}={\bf T}$ and ${\bf S}_{u}={\bf U}$. Then this maps to
\begin{equation}
\begin{gathered}
 P\!\left(H_I+2\mathbf S_I,H_I-2\mathbf S_I,\mu_i\right)
 \\[-2pt]
\downarrow
 \\[-2pt]
 \mathcal M=\mathcal N\,
 \operatorname{Sym}P\!\left({\cal C}_I^+,{\cal C}_I^-;\mu_i\right)1
\end{gathered}
\end{equation}
The normalisation factor and variables $\mu_i$ are given by
\begin{equation}
\begin{aligned}
\mathcal N&=\epsilon^3
\left(3-\sum_{i<j}\delta^-_{ij}\right)_3,~~~
\mu_i&=\epsilon\left(
\sum_{j\neq i}\delta^\pm_{ij}-2\right)^2.
\end{aligned}
\end{equation}
$Sym P({\cal C}^+_I,{\cal C}^-_I;\mu_i)$ denotes the symmetrisation of the Casimir operators ${\cal C}^+_I,{\cal C}^-_I$. The Casimir operators act as shift operators on functions of the Mellin variables. Suppressing the index $\pm$ and introducing the shift operators $\sigma_{IJ}$ such that 

\begin{equation}
\sigma_{st}:\quad
\begin{cases}
\delta_{12},\delta_{34}\to\delta_{12}+1,\delta_{34}+1,\\
\delta_{14},\delta_{23}\to\delta_{14}-1,\delta_{23}-1.\\
\delta_{13},\delta_{24} \to \delta_{13},\delta_{24} 
\end{cases}
\end{equation}
and similarly for the other two channels, then the Casimirs act as
\begin{equation}
\begin{aligned}
\frac{{\cal C}_s}{\epsilon}
&=(\delta_{13}+\delta_{14}+\delta_{23}+\delta_{24}-2)^2
+\tfrac43\\
&\quad-2\delta_{12}\delta_{34}(\sigma_{st}+\sigma_{su})\\
&\quad+2\delta_{14}\delta_{23}(\sigma_{tu}-1)
+2\delta_{13}\delta_{24}(\sigma_{ut}-1).
\end{aligned}
\end{equation}
And similarly for the other two channels. Recall $\epsilon=\frac{\alpha'}{R^2}$. One can readily verify the operator identities
\begin{equation}
 {\cal C}_s^\pm+ {\cal C}_t^\pm+ {\cal C}_u^\pm
=\sum_{i=1}^4\mu_i,
\end{equation}
In agreement with (\ref{10Dconstraints}).

\bigskip
\noindent{\bf Ten dimensional $AdS_5 \times S^5$ Virasoro-Shapiro.}  
The strategy now is very simple. We write down the curvature corrections we found using the usual Borel transform back in Mellin space, order by order. Then we can consider this more democratic transform. In the flat space limit $\epsilon=\frac{\alpha'}{R^2}$ is very small, and the relevant regime is $\delta^{\pm}_{ij} \sim \epsilon^{-1/2}$. Our results for the 10D amplitude can be written as~\footnote{We assume that, after removing the Mellin-space translation $s_I \to s_I - 2 N \nu_I$, the curvature correction at order $k$ grows at most as $N^k$ at fixed charge ratios. This is true for all curvature corrections we have considered, and explains why finitely many curvature corrections suffice to predict corrections to $\mathcal A_{10\mathrm D}$.}
\begin{equation}
\begin{aligned}
 \mathcal A_{10\mathrm D}({\bf S},{\bf T},H_s,H_t,H_u; \mu_i)
 = & A^{(0)}(\mathbf S,\mathbf T)\\
 &\hspace{-5em}+\tfrac{\alpha'}{R^2}\mathcal A^{(1)}_{10\mathrm D}
 (\mathbf S,\mathbf T,H_s,H_t,H_u)\\
 &\hspace{-5em} +\tfrac{\alpha'^2}{R^4}\mathcal A^{(2)}_{10\mathrm D}
 ({\bf S},{\bf T},H_s,H_t,H_u; \mu_i)+\cdots .
\end{aligned}
\end{equation}

Let us discuss these terms one by one. $A^{(0)}(\mathbf S,\mathbf T)$ is the flat-space Virasoro-Shapiro amplitude, but now  depending on 10D kinematics! it depends only on the 10D Mandelstam variables $\mathbf S,\mathbf T$, meaning that flat space exhibits an enhanced $SO(1,9)$ symmetry, which reduces the eight invariants to the usual two Mandelstam variables. This of course was predicted in \cite{Aprile:2020luw}, but we are now seeing how it arises from the explicit curvature corrections to the $AdS$ Virasoro-Shapiro amplitude. Let us now look at the following term. Curvature progressively resolves the additional invariants allowed by $SO(1,4) \times SO(5)$. The first curvature correction has the form  
\begin{equation}
\mathcal A^{(1)}_{10\mathrm D}
 (\mathbf S,\mathbf T,H_s,H_t,H_u)
=\sum_{\rm cyc}(H_s+H_t-H_u)\,
{\cal F}(\mathbf S,\mathbf T).
\end{equation}
The function ${\cal F}(\mathbf S,\mathbf T)={\cal F}(\mathbf T,\mathbf S)$ is symmetric and admits the following simple integral representation
\begin{equation}
\begin{aligned}
{\cal F}(S,T)={}&\frac{1}{24U^2}
\int_{\mathbb C}\frac{d^2z}{\pi}\,
\frac{|z|^{-2S}|1-z|^{-2U}}{|z|^2}\\
&\times\left[{\cal L}_0^2
+U\left(\frac12{\cal L}_0^2{\cal L}_1
-3{\cal L}_{010}\right)\right].
\end{aligned}
\end{equation}
The form of this correction can be understood in terms of 10D geometry. Recall the form of the Ricci tensor of $AdS_5 \times S^5$.
\begin{equation}
 R_{MN}=\frac{4}{R^2}
 \begin{pmatrix}
 -g_{\mathrm{AdS}_5} & 0 \\
 0 & g_{S^5}
 \end{pmatrix}.
\end{equation}
Using the 10D momenta introduced above we have
\begin{equation}
 H_t+H_u-H_s=-\frac{R^2}{4}R_{MN}
 (P_1^M P_2^N+P_3^M P_4^N).
\end{equation}

And similar for other channels. Thus the entire first curvature correction can be written as
\begin{equation}
\begin{aligned}
 \epsilon {\cal A}_{10}^{(1)}
 ={}&-\frac{\alpha'}{4}R_{MN}
 \Big[(P_1^M P_2^N+P_3^M P_4^N)\\
 &\qquad\times{\cal F}(\mathbf T,\mathbf U)
 +\text{crossed}\Big].
\end{aligned}
\end{equation}
Hence, the breaking of ten-dimensional Lorentz symmetry at first order in curvature is entirely encoded in a single insertion of the background Ricci tensor, multiplying a universal scalar worldsheet integral. Let us now look at the second correction. It is also interesting as it distinguishes the individual external ten-dimensional momenta for the first time. It takes the form
\begin{equation}
\begin{aligned}
{\cal A}_{10}^{(2)}
={}&{\cal V}(\mathbf S,\mathbf T)
+\sum_{\rm cyc}\Big[b_u^2{\cal F}_2(\mathbf S,\mathbf T)\\
&+b_sb_t{\cal G}(\mathbf S,\mathbf T)
+\big(d_u^2-\tfrac14 b_u^2\big)
{\cal J}(\mathbf S,\mathbf T)\Big],
\end{aligned}
\end{equation}
where 
\begin{equation}
 b_s=H_t+H_u-H_s,\quad
 d_s=\tfrac12(\mu_1+\mu_2-\mu_3-\mu_4),
\end{equation}
and similarly for the other channels. Furthermore
\begin{equation}
 {\cal J}(S,T)+{\cal J}(T,U)+{\cal J}(U,S)=0.
\end{equation}
The worldsheet integral representation for these is supplied in the appendix. 

As a further check of our results, consider the first
massive pole at $\mathbf S=1$. Through second order in
$\epsilon=\alpha'/R^2$, the singular terms combine
into a single shifted pole with factorised residue,
\begin{align}
{\cal A}_{10}&\sim
\frac{C_{12}C_{34}}{\mathbf S_\star-\mathbf S},
\\
\mathbf S_\star^2-\epsilon H_s
&=1-\epsilon^2\left(\frac{10}{3}+6\zeta_3\right)
+O(\epsilon^3),
\end{align}
where $C_{ij}=C(H_s;\mu_i,\mu_j)$.
Evaluating the pole condition on the corresponding
Casimir eigenvalues, we recover the strong coupling
spectrum of the first massive string level through
order $\lambda^{-3/4}$, in agreement with
integrability~\cite{Gromov:2011bz}.

We close with the following remark. Note that to the order we have computed
\begin{equation}
 \mathcal A_{10\mathrm D}({\bf S}_I,H_I, \mu_i; \frac{R^2}{\alpha'})=\mathcal A_{10\mathrm D}({\bf S}_I,-H_I, -\mu_i; -\frac{R^2}{\alpha'}),
\end{equation}
suggesting an AdS-sphere symmetry. This is reminiscent of the AdS-sphere symmetry of Mellin amplitudes in \cite{Aprile:2020mus,Fernandes:2025eqe}, but now for the full amplitude.

\bigskip
\noindent{\bf Conclusions.}  
In this Letter we combined worldsheet factorisation
with precision results from integrability to compute
the first five curvature corrections to the AdS
Virasoro--Shapiro amplitude for arbitrary Kaluza--Klein
modes. By studying the large-charge limit of our
results, we obtained the first two curvature corrections
to the ten-dimensional Virasoro--Shapiro amplitude.

The resulting expressions are remarkably simple.
The first correction is entirely determined by the
background Ricci tensor and a single scalar function
of the ten-dimensional Mandelstam variables, while
the second requires only four such functions.
This simplicity suggests that it may be considerably
more efficient to bootstrap the ten-dimensional
amplitude directly. The remarkably simple pole structure observed at the
first massive string level provides further motivation
for this approach. It would be interesting to understand
how the spectrum and structure constants of the dual
gauge theory constrain the analytic structure of the
ten-dimensional amplitude at higher string levels.

\bigskip
\noindent{\bf Acknowledgements.} We thank Tobias P.~Hansen for discussions on related topics. LFA is supported by the STFC grant ST/T000864/1. For the purpose of open access, the authors have applied a CC BY public copyright licence to any Author Accepted Manuscript (AAM) version arising
from this submission. AI tools were used during this work. The authors are responsible for all the ideas and its contents.  

\onecolumngrid
\clearpage
\appendix
\section{The second curvature correction}

\noindent\textbf{Differential operators.}
The operators outside and inside the cyclic sum in Eq.~\eqref{eq:kk-second}
both act on the flat-space amplitude $A^{(0)}(S,T)$. Products act from right
to left. The sum in $\mathcal L_{ST}$ runs over $(X,Y)=(S,T)$ and $(T,S)$.
\begingroup
\setlength{\jot}{2pt}
\begin{align}
 &\qquad\mathcal E=S\partial_S+T\partial_T,\qquad
 \mathcal C=\partial_S^2-\partial_S\partial_T+\partial_T^2,\qquad
 \partial_\pm=\partial_S\pm\partial_T .\notag\\[4pt]
\mathcal P_{N,\nu}&=
 \tfrac12 N(N+1)(N+2)\mathcal D_\nu^2
 +(N-1)(N+2)\mathcal D_\nu\mathcal B
 +\tfrac12(N-1)\mathcal B^2\notag\\
 &\quad{}+(N+2)(\mathcal E+5)[\mathcal D_\nu,\mathcal B]
 +\tfrac1{36}\big[2\mathcal E^2+(3N+35)\mathcal E+16(N+8)\big]\mathcal C ,\label{eq:kk-P}\\[3pt]
\mathcal L_{ST}&=\sum_{(X,Y)}\Bigl\{
 \tfrac16 X(X-1)[2X\partial_X+14-3X]\partial_X^2
 +\tfrac13[13X-7Y-3-7X(X-Y)]\partial_X\Bigr\}\notag\\
 &\quad{}+\tfrac16\big[ST(14-3U-3(U+1)\partial_+)
 -U(U+1)\big]\partial_S\partial_T\notag\\
 &\quad{}+\frac{64ST-12+16ST(S-T)\partial_-
                   -3S^2T^2\partial_-^2}{3(U+1)}
 +\tfrac13(16-13U)-4ST(U+1)\zeta_3 .\label{eq:kk-L}
\end{align}
\endgroup

\medskip
\noindent\textbf{Worldsheet integrals.}
For the four functions in $\mathcal A_{10}^{(2)}$ we write $(S,T,U)$ for
$(\mathbf S,\mathbf T,\mathbf U)$ and $\mathcal L_w$ for $\mathcal L_w(z)$
unless indicated otherwise. In the last three expressions, $(S\leftrightarrow T)$
acts on the entire integral.
\begingroup
\setlength{\jot}{1.6pt}
\begin{align}
&{\cal F}_2(S,T)=\frac{1}{23040U^2}
 \int_{\mathbb C}\frac{d^2z}{\pi}\,
 |z|^{-2S-2}|1-z|^{-2U}\notag\\
&\quad{}\times\Bigl\{
 16{\cal L}_0^4
 +U(13{\cal L}_0^4{\cal L}_1
 -60{\cal L}_0^2{\cal L}_{010}
 -360{\cal L}_{00100})
 +5U^2({\cal L}_0^2{\cal L}_1
 -6{\cal L}_{010})^2\Bigr\}.\label{eq:ws-F2}
\\[4pt]
&{\cal V}(S,T)=\frac{1}{2880U^4}
 \int_{\mathbb C}\frac{d^2z}{\pi}\,
 |z|^{-2S-2}|1-z|^{-2T-2}\notag\\
&\quad{}\times\Bigl\{
 -960+480(3U-4S){\cal L}_0
 +4(231S^2-166SU-293U^2){\cal L}_0^2
 +42(9U^2+22ST){\cal L}_0{\cal L}_1\notag\\
&\qquad{}-4S(12S^2-41SU-94U^2){\cal L}_0^3
 +4(36S^3-165S^2U-145SU^2+U^3)
 {\cal L}_0^2{\cal L}_1\notag\\
&\qquad{}+120U(32S^2+11SU-U^2){\cal L}_{010}
 -4800U^3\zeta_3
 -14S^2U(S+2U){\cal L}_0^4
 +2SU(2S+3U)(17S-14U){\cal L}_0^3{\cal L}_1\notag\\
&\qquad{}+3U^2(47U^2-56ST){\cal L}_0^2{\cal L}_1^2
 -60SU(S-U)(4S+5U){\cal L}_0{\cal L}_{010}
 +60U(4S^3-17S^2U+SU^2-12U^3)
 {\cal L}_1{\cal L}_{010}\notag\\
&\qquad{}+480U^3(U-16T)\zeta_3{\cal L}_0
 +180U^2[10S(S-U)+T(2T^2-7TU-10U^2){\cal L}_1]
 ({\cal L}_{0110}-2\zeta_3{\cal L}_0)\notag\\
&\qquad{}+S^2U^2(S+2U)
 (7{\cal L}_0^4{\cal L}_1
 -60{\cal L}_0^2{\cal L}_{010}
 +360{\cal L}_{00100})
 -2SU^2(8S^2+21SU+22U^2){\cal L}_0^3{\cal L}_1^2
 \notag\\
&\qquad{}+30SU^2(S+2U)(2S+3U)
 {\cal L}_0{\cal L}_1{\cal L}_{010}
 +30TU^3(11T+16U){\cal L}_1^2
 ({\cal L}_{010}-4\zeta_3)
 -540SU^3(3S+4U)\operatorname{Re}{\cal L}_{01010}
 \notag\\
&\qquad{}+1080STU^2(S-3U){\cal L}_{10001}
 -60U^3(5U^2+22ST)\zeta_3{\cal L}_0{\cal L}_1
 +1080U^3(U^2-16ST)\zeta_5\Bigr\}
 +(S\leftrightarrow T).\label{eq:ws-V}
\\[4pt]
&{\cal G}(S,T)=\frac{1}{5760U^6}
 \int_{\mathbb C}\frac{d^2z}{\pi}\,
 |z|^{-2S-2}|1-z|^{-2T-2}\notag\\
&\quad{}\times\Bigl\{
 540+60(4T-7U){\cal L}_0
 +6(10S^2+23SU-4U^2){\cal L}_0^2
 +3(81U^2+20ST){\cal L}_0{\cal L}_1\notag\\
&\qquad{}+24SU^2{\cal L}_0^3
 -3U^2(81S+29U){\cal L}_0^2{\cal L}_1
 +90U^2(S-U){\cal L}_{010}
 +SU^2(15S-U){\cal L}_0^3{\cal L}_1\notag\\
&\qquad{}+\tfrac32 U^2(13U^2-5ST)
 {\cal L}_0^2{\cal L}_1^2
 -30U^2(3T^2-2TU+U^2){\cal L}_1{\cal L}_{010}
 -90TU^2(2T+U^2{\cal L}_1)
 ({\cal L}_{0110}-2\zeta_3{\cal L}_0)\notag\\
&\qquad{}+75SU^3{\cal L}_0{\cal L}_{010}
 +4SU^4{\cal L}_0^3{\cal L}_1^2
 +15SU^3(S-T){\cal L}_0{\cal L}_1{\cal L}_{010}
 +30STU^3{\cal L}_1^2{\cal L}_{010}
 +270SU^4{\cal L}_{10001}\notag\\
&\qquad{}-810U^5\zeta_5
 +\tfrac54 STU^4
 ({\cal L}_0^2{\cal L}_1-6{\cal L}_{010})
 ({\cal L}_0{\cal L}_1^2-6{\cal L}_{010}(1-z))
 \Bigr\}+(S\leftrightarrow T).\label{eq:ws-G}
\\[4pt]
&{\cal J}(S,T)=\frac{1}{11520U^4}
 \int_{\mathbb C}\frac{d^2z}{\pi}\,
 |z|^{-2S-2}|1-z|^{-2T-2}\notag\\
&\quad{}\times\Bigl\{
 108{\cal L}_0({\cal L}_0-{\cal L}_1)
 +4(17U-12S){\cal L}_0^3
 +12(12S-5U){\cal L}_0^2{\cal L}_1
 +240U{\cal L}_{010}\notag\\
&\qquad{}-14SU{\cal L}_0^4
 +2U(34S+19U){\cal L}_0^3{\cal L}_1
 +24U^2{\cal L}_0^2{\cal L}_1^2
 +60U(4T+U){\cal L}_0{\cal L}_{010}
 +120SU{\cal L}_1{\cal L}_{010}\notag\\
&\qquad{}+60U[4(S-U)-3U(2S+9U){\cal L}_1]
 ({\cal L}_{0110}-2\zeta_3{\cal L}_0)
 +7SU^2{\cal L}_0^4{\cal L}_1
 -2U^2(8S+21U){\cal L}_0^3{\cal L}_1^2\notag\\
&\qquad{}-60SU^2{\cal L}_0^2{\cal L}_{010}
 +30U^2(2S+7U){\cal L}_0{\cal L}_1{\cal L}_{010}
 +330U^3{\cal L}_1^2({\cal L}_{010}-4\zeta_3)
 +1320U^3\zeta_3{\cal L}_0{\cal L}_1\notag\\
&\qquad{}+360SU^2{\cal L}_{00100}
 -1620U^3\operatorname{Re}{\cal L}_{01010}
 +1080U^2(2U-S){\cal L}_{10001}
 +10800U^3\zeta_5\Bigr\}
 +(S\leftrightarrow T).\label{eq:ws-J}
\end{align}
\endgroup

\clearpage

\section{Low-energy expansion}

Defining $P=\mathbf S\mathbf T\mathbf U$ and
$Q=\mathbf S^2+\mathbf S\mathbf T+\mathbf T^2$,
the low-energy expansion of the first two curvature
corrections through weight seven reads
\begin{align}
\mathcal A_{10}^{(1)}
&=\sum_{\rm cyc}H_s\left[
 \frac{\mathbf S^2+\mathbf T\mathbf U}{6\mathbf S P^2}
 -\frac32\zeta_5-\frac23\mathbf S\zeta_3^2
 -\frac{19\mathbf S^2+21Q}{16}\zeta_7+\cdots\right] ,
\\[4pt]
\mathcal A_{10}^{(2)}
&=-\frac{19Q^2}{72P^3}
 +\sum_{\rm cyc}\left[
 \frac{H_s^2(\mathbf S^4+P\mathbf S
 +2\mathbf T^2\mathbf U^2)}{30\mathbf S^2P^3}
 +\frac{(3d_s^2+29H_tH_u)
 (3P\mathbf S^2-Q^2\mathbf S-2PQ)}
 {480P^4}\right]\notag\\
&\quad+\frac{33}{2}\zeta_5
 +\zeta_7\left[\frac{413}{12}Q
 +\frac{15}{128}\left(2\sum_I H_I^2
 +7\Bigl(\sum_i\mu_i\Bigr)^2\right)\right]+\cdots .
\end{align}
The polar terms agree with those obtained by applying
our prescription order by order to the supergravity
Mellin amplitude~\cite{Rastelli:2016nze,Aprile:2020luw}.
The terms proportional to $\zeta_5$ and $\zeta_3^2$
agree with the $\mathbb Z_2$-symmetric solution of
Refs.~\cite{Abl:2020dbx,Aprile:2020mus}.
At weight seven we find a discrepancy confined to two
coefficients. In the conventions of
Ref.~\cite{Abl:2020dbx}, we obtain
$B_2=259\zeta_7/4$ and $G_{4;0}=-5\zeta_7/8$,
which differ from the values quoted in
Ref.~\cite{Brown:2023zbr}. The integrated correlator
considered there is insensitive to both coefficients.

\twocolumngrid

% Use the APS style with article titles and author initials.
\makeatletter
\immediate\write\@auxout{\string\citation{KKstyle}}
\makeatother
\bibliographystyle{apsrev4-1}
% Allow a small amount of stretch in narrow reference columns.
\renewcommand{\bibpreamble}{\small\spaceskip=0.34em plus 0.3em minus 0.11em}
\bibliography{KKbib}

@misc{Alday:2026xfe,
    author = "Alday, Luis F. and Fleury, Thiago and Hansen, Tobias and Martins, Lucas N. S. and Zavaleta, Dennis",
    title = "{Scattering amplitudes in AdS$_5\times$ S$^5$ from the pure spinor superstring}",
    eprint = "2611.29622",
    archivePrefix = "arXiv",
    primaryClass = "hep-th",
    month = "11",
    year = "2026"
}

@article{Alday:2023jdk,
    author = "Alday, Luis F. and Hansen, Tobias and Silva, Joao A.",
    title = "{Emergent Worldsheet for the AdS Virasoro-Shapiro Amplitude}",
    eprint = "2305.03593",
    archivePrefix = "arXiv",
    primaryClass = "hep-th",
    doi = "10.1103/PhysRevLett.131.161603",
    journal = "Phys. Rev. Lett.",
    volume = "131",
    number = "16",
    pages = "161603",
    year = "2023"
}

@article{Alday:2023mvu,
    author = "Alday, Luis F. and Hansen, Tobias",
    title = "{The AdS Virasoro-Shapiro amplitude}",
    eprint = "2306.12786",
    archivePrefix = "arXiv",
    primaryClass = "hep-th",
    doi = "10.1007/JHEP10(2023)023",
    journal = "JHEP",
    volume = "10",
    pages = "023",
    year = "2023"
}

@article{Alday:2022uxp,
    author = "Alday, Luis F. and Hansen, Tobias and Silva, Joao A.",
    title = "{AdS Virasoro-Shapiro from dispersive sum rules}",
    eprint = "2204.07542",
    archivePrefix = "arXiv",
    primaryClass = "hep-th",
    doi = "10.1007/JHEP10(2022)036",
    journal = "JHEP",
    volume = "10",
    pages = "036",
    year = "2022"
}

@article{Alday:2022xwz,
    author = "Alday, Luis F. and Hansen, Tobias and Silva, Joao A.",
    title = "{AdS Virasoro-Shapiro from single-valued periods}",
    eprint = "2209.06223",
    archivePrefix = "arXiv",
    primaryClass = "hep-th",
    doi = "10.1007/JHEP12(2022)010",
    journal = "JHEP",
    volume = "12",
    pages = "010",
    year = "2022"
}

@misc{Alday:2026pij,
    author = "Alday, Luis F. and Hansen, Tobias",
    title = "{AdS Virasoro-Shapiro from the Worldsheet}",
    eprint = "2612.07797",
    archivePrefix = "arXiv",
    primaryClass = "hep-th",
    month = "12",
    year = "2026"
}

@misc{Alday:2026ukh,
    author = "Alday, Luis F.",
    title = "{Worldsheet Factorisation and String Scattering in AdS}",
    eprint = "2612.28047",
    archivePrefix = "arXiv",
    primaryClass = "hep-th",
    month = "12",
    year = "2026"
}

@article{Binder:2019jwn,
    author = "Binder, Damon J. and Chester, Shai M. and Pufu, Silviu S. and Wang, Yifan",
    title = "{$ \mathcal{N} $ = 4 Super-Yang-Mills correlators at strong coupling from string theory and localization}",
    eprint = "1902.06263",
    archivePrefix = "arXiv",
    primaryClass = "hep-th",
    reportNumber = "PUPT-2582",
    doi = "10.1007/JHEP12(2019)119",
    journal = "JHEP",
    volume = "12",
    pages = "119",
    year = "2019"
}

@article{Chester:2020dja,
    author = "Chester, Shai M. and Pufu, Silviu S.",
    title = "{Far beyond the planar limit in strongly-coupled $ \mathcal{N} $ = 4 SYM}",
    eprint = "2003.08412",
    archivePrefix = "arXiv",
    primaryClass = "hep-th",
    reportNumber = "PUPT-2616",
    doi = "10.1007/JHEP01(2021)103",
    journal = "JHEP",
    volume = "01",
    pages = "103",
    year = "2021"
}

@article{Ekhammar:2024rfj,
    author = "Ekhammar, Simon and Gromov, Nikolay and Ryan, Paul",
    title = "{New approach to strongly coupled $ \mathcal{N} $ = 4 SYM via integrability}",
    eprint = "2406.02698",
    archivePrefix = "arXiv",
    primaryClass = "hep-th",
    doi = "10.1007/JHEP12(2024)165",
    journal = "JHEP",
    volume = "12",
    pages = "165",
    year = "2024"
}

@misc{Ekhammar:2026sli,
    author = "Ekhammar, Simon and Georgoudis, Alessandro and Gromov, Nikolay",
    title = "{Structure Constants of Planar N=4 SYM at Any Coupling}",
    eprint = "2611.21843",
    archivePrefix = "arXiv",
    primaryClass = "hep-th",
    reportNumber = "QMUL-PH-26-42",
    month = "11",
    year = "2026"
}

@article{Alday:2023flc,
    author = "Alday, Luis F. and Hansen, Tobias and Silva, Joao A.",
    title = "{On the spectrum and structure constants of short operators in N=4 SYM at strong coupling}",
    eprint = "2303.08834",
    archivePrefix = "arXiv",
    primaryClass = "hep-th",
    doi = "10.1007/JHEP08(2023)214",
    journal = "JHEP",
    volume = "08",
    pages = "214",
    year = "2023"
}

@article{Julius:2024ewf,
    author = "Julius, Julius and Sokolova, Nika Sergeevna",
    title = "{Unmixing sub-leading Regge trajectories of $ \mathcal{N} $ = 4 Super-Yang-Mills}",
    eprint = "2409.07529",
    archivePrefix = "arXiv",
    primaryClass = "hep-th",
    doi = "10.1007/JHEP04(2025)200",
    journal = "JHEP",
    volume = "04",
    pages = "200",
    year = "2025"
}

@misc{Ekhammar:2026Order4,
    author = "Ekhammar, Simon and Georgoudis, Alessandro and Gromov, Nikolay and Hansen, Tobias",
    title = "{AdS Virasoro-Shapiro Order 4: A New Hope}",
    eprint = "2612.35480",
    archivePrefix = "arXiv",
    primaryClass = "hep-th",
    month = "12",
    year = "2026"
}

@misc{Ekhammar:2026deo,
    author = "Ekhammar, Simon and Georgoudis, Alessandro and Gromov, Nikolay and Hansen, Tobias",
    title = "{AdS Virasoro-Shapiro Order 3: Return of the Integrability}",
    eprint = "2612.29535",
    archivePrefix = "arXiv",
    primaryClass = "hep-th",
    month = "12",
    year = "2026"
}

@article{Bercini:2022SoV,
    author        = {Bercini, Carlos and Homrich, Alexandre and Vieira, Pedro},
    title         = {Structure constants in {$\mathcal{N}=4$} supersymmetric {Yang--Mills} theory and separation of variables},
    journal       = {Phys. Rev. D},
    volume        = {110},
    number        = {12},
    pages         = {L121901},
    year          = {2024},
    doi           = {10.1103/PhysRevD.110.L121901},
    eprint        = {2210.04923},
    archivePrefix = {arXiv},
    primaryClass  = {hep-th}
}

@article{Bargheer:2026SoV,
    author        = {Bargheer, Till and Bercini, Carlos and Lefundes, Gabriel and Ryan, Paul},
    title         = {Structure constants from {Q} systems and separation of variables},
    journal       = {Phys. Rev. D},
    volume        = {114},
    number        = {8},
    pages         = {L081904},
    year          = {2026},
    doi           = {10.1103/tm1j-wxq7},
    eprint        = {2603.26617},
    archivePrefix = {arXiv},
    primaryClass  = {hep-th}
}

@article{CaronHuot:2024CCZ,
    author = {Caron-Huot, Simon and Coronado, Frank and Zahraee, Zahra},
    title = {Bootstrapping {$\mathcal{N}=4$} {sYM} correlators using integrability and localization},
    journal = {JHEP},
    volume = {05},
    year = {2025},
    pages = {220},
    doi = {10.1007/JHEP05(2025)220},
    eprint = {2412.00249},
    archivePrefix = {arXiv},
    primaryClass = {hep-th}
}

@article{Basso:2025BG,
    author = {Basso, Benjamin and Georgoudis, Alessandro},
    title = {Exploring structure constants in planar {$\mathcal{N}=4$} {SYM}: from small spin to strong coupling},
    journal = {JHEP},
    volume = {12},
    year = {2025},
    pages = {119},
    doi = {10.1007/JHEP12(2025)119},
    eprint = {2504.07922},
    archivePrefix = {arXiv},
    primaryClass = {hep-th}
}

@article{Alday:2024ANVZ,
    author = {Alday, Luis F. and Nocchi, Maria and Virally, Cl{\'e}ment and Zhou, Xinan},
    title = {On the {Regge} behaviour of the {AdS} {Virasoro--Shapiro} amplitude},
    journal = {JHEP},
    volume = {04},
    year = {2025},
    pages = {064},
    doi = {10.1007/JHEP04(2025)064},
    eprint = {2409.03695},
    archivePrefix = {arXiv},
    primaryClass = {hep-th}
}

@misc{NADAV,
  author = {Drukker, Nadav},
  title  = {{The spectrum of strings on AdS$_{5}${\(\times\)}S$^{5}$}},
  year   = {to appear}
}

@misc{Cho:2026agh,
    author = "Cho, Minjae and Gomide, Jo{\~a}o and Pitombo, Rodrigo S. and Scheinpflug, Jaroslav",
    title = "{AdS Boundary Correlators from String Field Theory}",
    eprint = "2612.35648",
    archivePrefix = "arXiv",
    primaryClass = "hep-th",
    month = "12",
    year = "2026"
}

@article{Fardelli:2023fyq,
    author = {Fardelli, Giulia and Hansen, Tobias
              and Silva, Joao A.},
    title = {{AdS Virasoro-Shapiro amplitude with KK modes}},
    eprint = {2308.03683},
    archivePrefix = {arXiv},
    primaryClass = {hep-th},
    doi = {10.1007/JHEP11(2023)064},
    journal = {JHEP},
    volume = {11},
    pages = {064},
    year = {2023}
}

@article{Wang:2025pjo,
    author = {Wang, Bo and Wu, Di and Yuan, Ellis Ye},
    title = {{Kaluza-Klein AdS Virasoro-Shapiro Amplitude
              near Flat Space}},
    eprint = {2503.01964},
    archivePrefix = {arXiv},
    primaryClass = {hep-th},
    doi = {10.1103/v72s-rv7y},
    journal = {Phys. Rev. Lett.},
    volume = {135},
    number = {4},
    pages = {041603},
    year = {2025}
}

@article{Aprile:2020luw,
    author = "Aprile, Francesco and Vieira, Pedro",
    title = "{Large $p$ explorations. From SUGRA to big STRINGS in Mellin space}",
    eprint = "2007.09176",
    archivePrefix = "arXiv",
    primaryClass = "hep-th",
    doi = "10.1007/JHEP12(2020)206",
    journal = "JHEP",
    volume = "12",
    pages = "206",
    year = "2020"
}

@article{Aprile:2020mus,
    author = "Aprile, F. and Drummond, J. M. and Paul, H. and Santagata, M.",
    title = "{The Virasoro-Shapiro amplitude in AdS$_{5}$ {\(\times\)} S$^{5}$ and level splitting of 10d conformal symmetry}",
    eprint = "2012.12092",
    archivePrefix = "arXiv",
    primaryClass = "hep-th",
    doi = "10.1007/JHEP11(2021)109",
    journal = "JHEP",
    volume = "11",
    pages = "109",
    year = "2021"
}

@article{Abl:2020dbx,
    author = "Abl, Theresa and Heslop, Paul and Lipstein, Arthur E.",
    title = "{Towards the Virasoro-Shapiro amplitude in AdS$_{5} \times S^{5}$}",
    eprint = "2012.12091",
    archivePrefix = "arXiv",
    primaryClass = "hep-th",
    reportNumber = "DCPT-20/23",
    doi = "10.1007/JHEP04(2021)237",
    journal = "JHEP",
    volume = "04",
    pages = "237",
    year = "2021"
}

@article{Aprile:2022tzr,
    author = "Aprile, F. and Drummond, J. M. and Glew, R. and Santagata, M.",
    title = "{One-loop string amplitudes in AdS$_{5}${\(\times\)}S$^{5}$: Mellin space and sphere splitting}",
    eprint = "2207.13084",
    archivePrefix = "arXiv",
    primaryClass = "hep-th",
    doi = "10.1007/JHEP02(2023)087",
    journal = "JHEP",
    volume = "02",
    pages = "087",
    year = "2023"
}

@article{Gromov:2011bz,
    author = "Gromov, Nikolay and Valatka, Saulius",
    title = "{Deeper Look into Short Strings}",
    eprint = "1109.6305",
    archivePrefix = "arXiv",
    primaryClass = "hep-th",
    doi = "10.1007/JHEP03(2012)058",
    journal = "JHEP",
    volume = "03",
    pages = "058",
    year = "2012"
}

@article{Fernandes:2025eqe,
    author = "Fernandes, Bruno and Goncalves, Vasco and Huang, Zhongjie and Tang, Yichao and Vilas Boas, Joao and Yuan, Ellis Ye",
    title = "{AdS{\(\times\)}S Mellin Bootstrap, Hidden 10D Symmetry and Five-Point Kaluza-Klein Functions in N=4 Supersymmetric Yang-Mills Theory}",
    eprint = "2507.14124",
    archivePrefix = "arXiv",
    primaryClass = "hep-th",
    doi = "10.1103/3qyd-n621",
    journal = "Phys. Rev. Lett.",
    volume = "136",
    number = "8",
    pages = "081602",
    year = "2026"
}

@article{Rastelli:2016nze,
    author = "Rastelli, Leonardo and Zhou, Xinan",
    title = "{Mellin amplitudes for $AdS_5\times S^5$}",
    eprint = "1608.06624",
    archivePrefix = "arXiv",
    primaryClass = "hep-th",
    doi = "10.1103/PhysRevLett.118.091602",
    journal = "Phys. Rev. Lett.",
    volume = "118",
    number = "9",
    pages = "091602",
    year = "2017"
}

@article{Caron-Huot:2018kta,
    author = "Caron-Huot, Simon and Trinh, Anh-Khoi",
    title = "{All tree-level correlators in AdS$_{5}${\(\times\)}S$_{5}$ supergravity: hidden ten-dimensional conformal symmetry}",
    eprint = "1809.09173",
    archivePrefix = "arXiv",
    primaryClass = "hep-th",
    doi = "10.1007/JHEP01(2019)196",
    journal = "JHEP",
    volume = "01",
    pages = "196",
    year = "2019"
}

@misc{Basso:2015zoa,
    author = "Basso, Benjamin and Komatsu, Shota and Vieira, Pedro",
    title = "{Structure Constants and Integrable Bootstrap in Planar N=4 SYM Theory}",
    eprint = "1505.06745",
    archivePrefix = "arXiv",
    primaryClass = "hep-th",
    month = "5",
    year = "2015"
}

@article{Basso:2022nny,
    author = "Basso, Benjamin and Georgoudis, Alessandro and Sueiro, Arthur Klemenchuk",
    title = "{Structure Constants of Short Operators in Planar N=4 Supersymmetric Yang-Mills Theory}",
    eprint = "2207.01315",
    archivePrefix = "arXiv",
    primaryClass = "hep-th",
    doi = "10.1103/PhysRevLett.130.131603",
    journal = "Phys. Rev. Lett.",
    volume = "130",
    number = "13",
    pages = "131603",
    year = "2023"
}

@article{Brown:2023zbr,
    author = "Brown, Augustus and Heslop, Paul and Wen, Congkao and Xie, Haitian",
    title = "{Integrated correlators in $\mathcal{N}=4$ SYM beyond localisation}",
    eprint = "2308.07219",
    archivePrefix = "arXiv",
    primaryClass = "hep-th",
    reportNumber = "QMUL-PH-23-13",
    doi = "10.1103/PhysRevLett.132.101602",
    journal = "Phys. Rev. Lett.",
    volume = "132",
    number = "10",
    pages = "101602",
    year = "2024"
}

@CONTROL{KKstyle, author="48", editor="1", pages="1", title="0", year="0"}

\end{document}